\pdfoutput=1
\documentclass[11pt,a4paper]{article}
\usepackage{jheppub} 

\usepackage[utf8]{inputenc}

\usepackage{amsfonts}
\usepackage{amssymb}
\usepackage{comment}
\usepackage{graphicx}
\usepackage{amsmath}
\usepackage{tabu}
\usepackage{dsfont}
\usepackage{float}
\usepackage{amsthm}
\usepackage{slashed}
\usepackage{setspace}
\usepackage[labelformat=simple]{subcaption}

\usepackage[font=small, labelfont=bf]{caption}
\usepackage{amsmath, amsthm, amssymb, amsfonts}
\usepackage{multirow}
\usepackage{graphicx}
\usepackage{float}
\usepackage[numbers,sort&compress]{natbib}
\usepackage{jheppub}
\usepackage{enumerate}

\newcommand{\nn}{\nonumber}

\newcommand{\Tr}{\mathrm{Tr}}

\newcommand{\cA}{\mathcal{A}}

\newcommand{\cV}{\mathcal{V}}
\newcommand{\cR}{\mathcal{R}}

\newcommand{\cO}{\mathcal{O}}

\newcommand{\ee}{\mathrm{e}}

\usepackage{comment}

\newcommand{\fft}[2]{\frac{#1}{#2}}
\newcommand{\ft}[2]{{\textstyle{\frac{#1}{#2}}}}

\newcommand{\nc}{\newcommand}
\nc{\beq}{\begin{equation}}
\nc{\eeq}{\end{equation}}
\nc{\bea}{\begin{eqnarray}}
\nc{\eea}{\end{eqnarray}}

\usepackage{tikz} 
\usetikzlibrary{shapes,arrows,positioning,automata,backgrounds,calc,er,patterns}
\usepackage[compat=1.0.0]{tikz-feynman}

\usepackage{tikz-feynhand}

\newcommand{\STr}{\operatorname{STr}}

\newcommand{\Td}{\operatorname{Td}}
\newcommand{\ch}{\operatorname{ch}}
\newcommand{\Sym}{\operatorname{Sym}}

\newcommand{\dd}{\mathrm d}

\newcommand{\id}{\mathbf 1}

\theoremstyle{remark}

\theoremstyle{plain}

\usetikzlibrary{arrows,snakes,shapes.arrows,decorations.markings}
     \tikzset{>=triangle 90}
     \tikzstyle{bbc}=[draw,circle,fill=black,scale=.75]
     \tikzstyle{rc}=[circle,fill=red,scale=.6]
     \tikzstyle{wc}=[draw,circle,scale=.75]

\def\be{\begin{eqnarray}}
\def\ee{\end{eqnarray}}
\def\0{\nonumber}

\definecolor{darkgreen}{rgb}{0.23, 0.56, 0.22}

\def\a{\alpha}
\def\b{\beta}

\def\0{\nonumber}

\def\cO{\mathcal{O}}

\allowdisplaybreaks[2]
\numberwithin{equation}{section}

\usepackage{footnotebackref}

\preprint{LITP-26-27}

\title{$(\alpha')^4$ couplings from one loop in eleven dimensions}

\author[a]{James Liu,}
\author[b]{Ruben Minasian,}
\author[c]{Raffaele Savelli,}
\author[d,e]{Andreas Schachner}

\affiliation[a]{Leinweber Institute for Theoretical Physics, Randall Laboratory of Physics, University of Michigan,
Ann Arbor, MI 48109-1040, USA}
\affiliation[b]{Institut de Physique Th{\'e}orique, Universit{\'e} Paris Saclay, CNRS, CEA, 91191 Gif-sur-Yvette Cedex, France}
\affiliation[c]{Dipartimento di Fisica, Universit{\`a} di Roma Tor Vergata and INFN - Sezione di Roma Tor Vergata, via della Ricerca
Scientifica, I-00133 Roma, Italy}
\affiliation[d]{Institute for Theoretical Physics, Heidelberg University, Philosophenweg 19, 69120~Heidelberg, Germany}
\affiliation[e]{Department of Physics, Cornell University, Ithaca, NY 14853, USA}

\emailAdd{jimliu@umich.edu}
\emailAdd{ruben.minasian@ipht.fr}
\emailAdd{raffaele.savelli@roma2.infn.it}
\emailAdd{a.schachner@thphys.uni-heidelberg.de}
\emailAdd{as3475@cornell.edu}

\abstract{
Recently, the existence of a novel ten-derivative coupling between the dilaton and the ten-dimensional Euler density in the one-loop effective action of Type II string theory has been established by Ashoke Sen using worldsheet methods \cite{Sen:2026xfy}. Its explicit logarithmic dependence on the string coupling, though, appears puzzling from the perspective of the soft-dilaton theorem. We provide a spacetime derivation of this interaction in Type IIA string theory by a one-loop computation in eleven-dimensional supergravity compactified on a circle, and identify its origin with a logarithmic threshold associated with the Kaluza--Klein tower. By evaluating the one-loop effective action on Calabi--Yau fivefolds and employing a local version of the index theorem, we reproduce both the functional dependence and the precise numerical coefficient of the expected coupling. We comment on the implications of our findings for the corresponding interaction in Type IIB string theory.
}

\keywords{}

\begin{document}

\maketitle

\bigskip

\section{Introduction}

The study of higher-derivative interactions has long played a central role in string theory. Determining the precise form of these couplings in the low-energy effective action is of intrinsic interest, as they encode some of the most distinctive features of string dynamics beyond the supergravity approximation. Moreover, their study provides a powerful means of testing string dualities and, in many instances, allows one to extract genuinely non-perturbative information~\cite{Green:1997tv,Green:1997di}. A further, more practical motivation comes from string phenomenology. Indeed, upon dimensional reduction, higher-derivative interactions in ten dimensions (10d) can give rise to $\alpha'$ corrections to the two-derivative effective action in lower dimensions~\cite{Antoniadis:1997eg,Becker:2002nn,Grimm:2013gma, Grimm:2013bha,Minasian:2015bxa,Grimm:2017okk,Cicoli:2021rub,Liu:2022bfg}.

Of particular relevance for the present work is a puzzle that recently arose in the study of logarithmic corrections to black-hole indices. Consider Type II string theory compactified on a Calabi--Yau threefold $M$. For four-dimensional BPS black holes carrying only Ramond-Ramond charges, the asymptotic value of the string coupling $g_s$ can be varied continuously and the corresponding supersymmetric index must be independent of it. Nevertheless, the one-loop supergravity computation of the logarithm of this index yields a term proportional to $\chi(M)\log(g_s)$, where $\chi(M)$ denotes the Euler characteristic of $M$~\cite{Sen:2026kyn}. As shown by Sen, this contribution is precisely cancelled by a one-loop coupling between the dilaton and the ten-dimensional Euler density~\cite{Sen:2026xfy,Sen:2026bzy,Sen:2026cyt}.

From the perspective of perturbative string theory, such a cancellation is rather surprising. Indeed, at fixed string-frame metric and fixed $\alpha'$, the dependence of the 10d effective action on the background value of the dilaton is ordinarily determined by the Euler characteristic of the worldsheet~\cite{Tseytlin:1988rr}. At genus $g$, one thus expects an overall factor of $g_s^{2g-2}$, so that the dependence on $g_s$ drops out at genus one. In particular, a naive application of the soft-dilaton theorem would imply that the torus one-point function of the zero-momentum dilaton vanishes~\cite{Bergman:1994qq,Rahman:1995ee}.

How, then, can a term proportional to $\log(g_s)$ arise at one loop? As explained in~\cite{Sen:2026xfy}, the presence of zero modes of the worldsheet superconformal ghosts in the odd-odd spin structure renders the application of the soft-dilaton theorem to the torus vacuum amplitude ambiguous. A direct computation of the dilaton one-point function in the non-linear sigma model with ten-dimensional target space $X$ gives a finite result proportional to $\chi(X)$. This implies the existence of a one-loop coupling between the dilaton and the ten-dimensional Euler density, which, for a constant dilaton $\langle\phi\rangle=\log(g_s)$, gives rise to a contribution proportional to $\chi(X)\log(g_s)$ to the string-frame effective action, with opposite signs in Type IIA and Type IIB string theory.

It is natural to ask how this logarithmic dependence arises from a spacetime perspective and, in particular, what fixes the numerical coefficient of the coupling. In Type IIA string theory, the background value of the dilaton is precisely the logarithm of the radius $R$ of the M-theory circle measured in string units, $\langle\phi\rangle=\log(g_s)=\log(R)$. This suggests looking for a logarithmic dependence on $R$ in the one-loop effective action of eleven-dimensional (11d) supergravity. Indeed, one-loop amplitudes in toroidally compactified 11d supergravity have long been used to determine higher-derivative interactions in Type II string theory~\cite{Green:1997as,Green:1997me,Russo:1997mk,Green:1999by}. More recently, this approach was employed in~\cite{Liu:2022bfg} to compute five-point eight-derivative couplings in Type IIB and in~\cite{Herderschee:2026aub} to derive the complete bosonic eight-derivative action of Type IIA string theory at tree level.\footnote{For prior work on higher-derivative couplings involving the dilaton in Type II, see e.g.~\cite{Liu:2019ses,Liu:2025uqu,Herderschee:2026ygp}.} The corresponding Type IIB couplings were obtained in the same work from tree-level string amplitudes with up to eight external states.

The one-loop coupling proposed by Sen arises at the next order in the derivative expansion, i.e.~at ten derivatives. A direct determination of its coefficient from the corresponding six-point amplitude would require disentangling the local contribution from factorization poles and non-analytic thresholds.

In this paper we circumvent this difficulty by evaluating the gauge-fixed one-loop determinant of the 11d supergravity multiplet on $X\times S^1$, where $X$ is a compact Calabi--Yau fivefold without boundary. To this end, we make use of the heat-kernel expansion~\cite{Vassilevich:2003xt}. On this class of backgrounds, the local index theorem~\cite{Atiyah:1973ad,Dai} allows us to determine the term of order $t^0$ in the small-$t$ expansion of the supertrace with a single, not necessarily constant dilaton insertion. We find that this term is proportional to the integral of the Euler density weighted by the dilaton fluctuation. The logarithmic dependence on $R$ arises upon evaluating the Schwinger proper-time integral and subtracting the infrared (IR) divergence at fixed string scale. Combining the background contribution with the term linear in the dilaton fluctuation, we recover Sen's Type IIA coupling with the precise coefficient $-1/24$ multiplying $\phi(x)\,\mathcal{E}^{(10)}(x)$ in our conventions. Our computation leaves undetermined terms that vanish on Calabi--Yau fivefolds, and we do not explicitly evaluate couplings involving derivatives of the dilaton.

The paper is organized as follows. In Section~\ref{sec:Idea}, we identify the two Schwinger integrals entering the six-point amplitude at ten derivatives. In Section~\ref{sec:Computation}, we derive the Type IIA coupling from the one-loop determinant of 11d supergravity. In Section~\ref{sec:Discussion}, we discuss the Type IIB case and the implications of T-duality for the non-linear completion of both couplings.

\section{The dilaton coupling at ten derivatives}\label{sec:Idea}

\subsection{The Euler density and the six-point vertex}

It has long been known that the leading stringy corrections to the ten-dimensional low-energy effective action of Type II superstring theory inferred from the tree-level four-graviton amplitude arise at the eight-derivative level, schematically of the form $(\alpha')^3 R^4$~\cite{Gross:1986iv,Grisaru:1986vi}, followed by twelve-derivative interactions of the form $(\alpha')^5 D^4R^4$~\cite{Russo:1997fi,Russo:1998he,Green:1999pv}. At the intermediate order $(\alpha')^4$, the only crossing-symmetric polynomial linear in the Mandelstam invariants that can multiply the four-graviton $R^4$ kinematical factor is proportional to $s+t+u$ and hence vanishes on shell~\cite{Green:2006gt}. This argument alone does not exclude interactions that first contribute at higher multiplicity.\footnote{A familiar example at eight derivatives is the ten-dimensional continuation of the eight-dimensional Euler density, $\epsilon_{10}\epsilon_{10}R^4$. Its term quartic in the graviton is a total derivative, so that its coefficient cannot be determined from the four-graviton amplitude~\cite{Tseytlin:2000sf}.} Explicit computations of the five-graviton amplitude have, however, established the absence of an independent local $R^5$ contribution both at tree level~\cite{Stieberger:2009rr} and at one loop~\cite{Richards:2008jg,Green:2013bza}.

It is natural to ask whether the absence of ten-derivative corrections persists upon including other massless fields of Type II superstring theory. At tree level, this is indeed the case, as follows from the structure of the $\alpha'$-expansion of closed superstring scattering amplitudes at arbitrary multiplicity~\cite{Schlotterer:2012ny,Stieberger:2013wea,Schlotterer:2018zce}. At one loop, however, the situation is more subtle. Already the four-graviton amplitude exhibits a non-analytic massless threshold at this order~\cite{Green:1999pv,Green:2008uj}. Turning to local interactions, we note that the ten-dimensional Euler density constitutes a contraction of five Riemann tensors whose integral is topological and hence invisible to perturbative graviton scattering amplitudes. This ceases to be the case once its coefficient acquires a dependence on the spacetime-varying dilaton.

The one-loop coupling proposed by Sen~\cite{Sen:2026xfy} is precisely of this form and reads
\begin{equation}\label{Eq:SenCoupl}
    S\supset \mp\,\frac{1}{24}\int_X\phi(x)\, \mathcal{E}^{(10)}(x)\,\mathrm{d}^{10}x\,,
\end{equation}
where $\phi(x)$ is the dilaton and the upper and lower signs correspond to Type IIA and Type IIB string theory, respectively.\footnote{We use the Euclidean path-integral weight $\mathrm{e}^{-S}$, whereas Sen uses $\mathrm{e}^{S}$.} We normalize the Euler form $E^{(10)}=\mathcal{E}^{(10)}(x)\,\mathrm{d}^{10}x$ such that $\int_X E^{(10)}=\chi(X)$ for a closed oriented 10d manifold $X$.\footnote{In an oriented orthonormal frame, with curvature two-form $\mathcal{R}^{ab}=\frac{1}{2}R^{ab}{}_{\mu\nu}\,\mathrm{d}x^\mu\wedge\mathrm{d}x^\nu$, we have
\begin{equation*}
\begin{aligned}
    E^{(10)} &= \frac{1}{(2\pi)^5\,2^5\,5!}\,
    \epsilon_{a_1\cdots a_{10}}\,\mathcal{R}^{a_1a_2}\wedge\cdots\wedge\mathcal{R}^{a_9a_{10}}\, ,\\
    \mathcal{E}^{(10)}(x) &= \frac{\sqrt{|g|}}{(4\pi)^5\,2^5\,5!}\,
    \delta^{\mu_1\cdots\mu_{10}}_{\nu_1\cdots\nu_{10}}
    \prod_{i=1}^{5} R_{\mu_{2i-1}\mu_{2i}}{}^{\nu_{2i-1}\nu_{2i}}\, ,
\end{aligned}
\end{equation*}
where $\delta^{\mu_1\cdots\mu_{10}}_{\nu_1\cdots\nu_{10}}=\det(\delta^{\mu_i}_{\nu_j})$ is the generalized Kronecker delta.} Expanding \eqref{Eq:SenCoupl} around flat space, the first non-trivial interaction arises at the level of five gravitons and one dilaton. Interestingly, momentum conservation and the anti-symmetry of the two Levi-Civita tensors imply that the corresponding contact interaction vanishes quadratically in the soft-dilaton limit. While the general one-loop six-point amplitude of Type II superstring theory is known in pure spinor superspace~\cite{Mafra:2016nwr,Mafra:2018qqe}, to the best of our knowledge, the coupling \eqref{Eq:SenCoupl} has not been extracted directly from its low-energy expansion.

\subsection{The two Schwinger integrals from the superparticle loop}

To understand how the Type IIA coupling in \eqref{Eq:SenCoupl} arises from an 11d superparticle loop, let us first recall the analogous computation at eight derivatives. For the class of interactions studied in~\cite{Green:1997as,Green:1997me,Russo:1997mk,Green:1999by} (see also \cite{Liu:2022bfg}), the one-loop amplitude of 11d supergravity compactified on a $n$-torus takes the factorized form
\begin{equation}
    \mathcal{A}=\frac{1}{\mathcal{V}_n}\;\mathcal{K}\times\mathcal{J}\,,
\end{equation}
where $\mathcal{V}_n$ is the volume of the internal torus in 11d-Planck-length units, $\mathcal{K}$ gives the kinematical structure of the amplitude and depends on momenta and polarizations of the external legs, while $\mathcal{J}$ is a Schwinger-type loop integral determined by the dynamics of the process. This remarkable simplification originates from the supersymmetry protection of the aforementioned processes, whereby the involved vertex operators provide exactly sixteen fermionic zero modes, and no additional contractions among non-zero modes. On the contrary, the particular coupling \eqref{Eq:SenCoupl} we want to focus on does not belong to such a BPS class: Having ten derivatives, it will involve a number of fermionic modes ranging from sixteen to twenty,\footnote{Fewer than sixteen fermionic factors cannot saturate the zero modes. More than twenty already supply too many external momenta for the local ten-derivative term.} and will require non-trivial contractions among worldline fields. The latter, in turn, are made using (fermionic and bosonic) Green's functions, which have short-distance singularities, thereby yielding those contact interactions from which unprotected amplitudes are generally not immune.

However, there is a situation in which things drastically simplify. Consider 11d supergravity compactified on a circle of dimensionless\footnote{The most natural choice will be to express $R$ in string units rather than 11d ones, as will be clear in Section \ref{sec:Dyn} when we specify the renormalization scheme.} radius $R$, restrict attention to a six-11d-graviton one-loop amplitude with a single external leg polarized along the $S^1$ (associated to the Type IIA dilaton), and select the ensuing interaction at ten derivatives. Then one can write
\begin{equation}\label{Eq:AlmostFact}
    \mathcal{A}|_{5h1\varphi}^{\partial^{10}}=\frac{1}{2\pi R}\,\left(\mathcal{K}^{(0)}\times\mathcal{J}_0+\mathcal{K}^{(1)}\times\mathcal{J}_1\right)\,,
\end{equation}
where now $\mathcal{K}^{(0)},\mathcal{K}^{(1)}$ are two independent kinematical factors, both containing ten powers of external momenta. The dynamical factors are
\begin{equation}\label{Eq:AlmostFact1}
    \mathcal{J}_0=\int_0^\infty\frac{{\rm d}t}{t}\sum_{m\in\mathbb{Z}}\mathrm{e}^{-\pi t\frac{m^2}{R^2}}\; ,\qquad \mathcal{J}_1=2\pi\int_0^\infty{\rm d}t\sum_{m\in\mathbb{Z}}\frac{m^2}{R^2}\mathrm{e}^{-\pi t\frac{m^2}{R^2}}\,,
\end{equation}
where $t$ denotes the Schwinger proper time of the virtual-particle worldline and $m$ the units of compact loop momentum. Note that $\mathcal{J}_1=\frac{\partial \mathcal{J}_0}{\partial \log(R)}$, which, since $\log(R)$ acts as a source for insertions of the dilaton field $\varphi$, gives the second term in \eqref{Eq:AlmostFact} a clear interpretation.\footnote{As we will see, the first term, instead, corresponds to the one-dilaton insertion arising from functional differentiation with respect to the trace part of the 10d gravity background.} The structure \eqref{Eq:AlmostFact} can be proved by an easy counting argument. Schematically, the 11d-graviton vertex operator looks like \cite{Green:1999by}
\begin{equation}\label{Eq:11dVertex}
    U_h= h(\dot{x}^2+\dot{x}k\mathcal{R}+k^2\mathcal{R}^2)\,,\qquad\;\mathcal{R}\sim \mathcal{S}\mathcal{S}\,,
\end{equation}
where $\dot{x},k$ denote the loop/external momentum respectively (the dot indicates derivative w.r.t.~worldline proper time) and $\mathcal{R}$ is a bilinear in the fermionic zero modes $\mathcal{S}$. Every term has total momentum degree two. Let us denote by $d$ the total power of external momenta $k$ coming from six vertex operators of the form \eqref{Eq:11dVertex}. Additional external momenta can come from the plane-wave factors $\mathrm{e}^{-{\rm i}k\cdot x}$. Let us denote by $s$ the number of Wick contractions among such plane-wave factors, corresponding to the $s$th-order in the Taylor expansion
\be
\begin{aligned}
\left\langle\prod_{i=1}^{6}e^{-ik_i\cdot x_i}\right\rangle
&=\exp\left[-\frac t2\sum_{i,j=1}^{6}
k_i\cdot k_j\,G_{\rm B}(u_i,u_j)\right]\\[0.5em]
&=\sum_{s=0}^{\infty}\frac{t^s}{s!}
\left[-\frac12\sum_{i,j=1}^{6}
k_i\cdot k_j\,G_{\rm B}(u_i,u_j)\right]^s\,,
\end{aligned}
\ee
where we have used the bosonic Green function $\langle x^\mu(t_i)x^\nu(t_j)\rangle=t\,\delta^{\mu\nu}G_{\rm B}(u_i,u_j)$ and rescaled the proper-time variables as $t_i=tu_i$, $0\leq u_i\leq1$.\footnote{Fermion contractions (through the fermionic Green function), instead, do not introduce powers of the proper time.} One last source of external momentum is velocities contracted into plane waves
\be
\dot x_i^\mu\,e^{-ik_j\cdot x_j}
\ \xrightarrow{\mathrm{Wick}}\
-i k_j^\mu\partial_{u_i}G_{\rm B}(u_i,u_j)
\,e^{-ik_j\cdot x_j}
\sim k\,,
\ee
giving just one power of $k$ and no powers of $t$. Let us denote by $b$ the number of such contractions. Finally, denote by $a$ the number of pairs of loop momenta along the non-compact directions contracted together
\be
\langle\dot x_i^\mu\dot x_j^\nu\rangle
=\frac1t\delta^{\mu\nu}
\partial_{u_i}\partial_{u_j}G_{\rm B}(u_i,u_j)
\sim t^{-1}\,,
\ee
and by $c$ the number of compact loop momenta, i.e.~the power of $m/R$. Notice that $c\leq 2$, since compact loop momenta can only arise from a single vertex. With these definitions, we have
\begin{equation}\label{Eqs:Constrs}
    2s+b+d=10\; ,\qquad 2a+c+b+d=12\,, 
\end{equation}
where the first equation comes from the restriction to ten derivatives and the second equation comes from considering six vertices of the form \eqref{Eq:11dVertex}. Remembering that gaussian integration over the non-compact loop momenta produces a factor of $t^{-5}$ and the six insertions a factor of $t^6$, we will have a Schwinger integral of the form
\be
\int_0^\infty\frac{{\rm d}t}{t}t^{1-a+s}\sum_{m\in\mathbb{Z}}\left(\sqrt{2\pi}\,\frac{m}{R}\right)^{c}\mathrm{e}^{-\pi t\frac{m^2}{R^2}}=\int_0^\infty\frac{{\rm d}t}{t}\sum_{m\in\mathbb{Z}}\left(\sqrt{2\pi \,t}\,\frac{m}{R}\right)^{c}\mathrm{e}^{-\pi t\frac{m^2}{R^2}}\,.
\ee
where we have used that, from Eqs. \eqref{Eqs:Constrs} we have $s-a+1=c/2$. The values of $c$ can only be $c=0$ and $c=2$, because the case $c=1$ is killed by the sum over positive and negative integers. These values reproduce respectively the two integrals shown in \eqref{Eq:AlmostFact1}.

Physically, we can interpret these two integrals as the result of the variation of a single integral with respect to the background source of the dilaton. This source indeed consists of two parts: The trace of the ten-dimensional background metric and the size of the circle. The basic object to differentiate includes the factor $\mathrm{e}^{-\pi t H}$, where $H$ is the worldline hamiltonian of the virtual particle, $H=p^2+\frac{m^2}{R^2}$, with $p=\dot{x}$ the non-compact loop momentum. Using that the 11d metric for vanishing KK vector is $ds_{11}^{2}=
\mathrm{e}^{-2\phi/3}g^{(s)}_{\mu\nu}dx^\mu dx^\nu
+\mathrm{e}^{4\phi/3}dy^2$, where $g^{(s)}_{\mu\nu}$ is the Type-IIA metric in string frame, for a constant fluctuation $\phi=\langle\phi\rangle+\varphi$ we have
\be
\delta_{\phi}\mathrm{e}^{-\pi t H}=\frac{2}{3}\left(-p^2+2 \frac{m^2}{R^2}\right)\pi t\, \varphi\, \mathrm{e}^{-\pi t H}\,.
\ee
Taking into account the five 10d-graviton insertions and the gaussian integral over $p$, the two above terms give respectively the two integrals in \eqref{Eq:AlmostFact1}.

\section{The Type IIA coupling from eleven dimensions}\label{sec:Computation}

We can now split our computation of \eqref{Eq:AlmostFact} in the kinematical part, i.e.~the calculation of the $\mathcal{K}$ factors, and the dynamical part, i.e.~the evaluation of the (suitably regulated) $\mathcal{J}$ integrals. After setting the stage, we will perform them in turn, and then conclude with a number of comments.

\subsection{The one-loop determinant and its dilaton variation}

Despite the progress we made in reaching a quasi factorization of the amplitude, computing the kinematical factors is still rather challenging. One would have to go through all the individual six-point worldline contractions, polarization algebra, momentum expansion, and, more problematically, deal with contact interactions.

Instead, we will follow another route. We will use standard heat-kernel techniques, combined with a local version of the index theorem, to compute the $\mathcal{K}$'s on a special family of gravity backgrounds, and then comment on the case of general backgrounds. Not only will this method spare us from going through all the above-mentioned difficulties, but also it will not require us to compute all the factorization poles and non-analytic thresholds that one needs to identify when deriving local effective couplings from scattering amplitudes.

We take the (Euclidean) ten-dimensional spacetime $X$ to be a compact, K\"ahler, and Ricci-flat manifold without boundary (i.e.~a Calabi--Yau fivefold with a not necessarily strict $SU(5)$ holonomy). The M-theory circle has periodic fermions and we consider a trivial background for both the four-form flux and the KK gauge field. 

For a differential operator $D$ acting on a real bosonic field $\Phi$, expanding the action around a background gives
\begin{equation}
 S[\langle\Phi\rangle+\eta]=S[\langle\Phi\rangle]+\frac12\eta D\eta
                       +O(\eta^3)\,.
\end{equation}
Functional integrating the quadratic fluctuations gives the one-loop determinant and consequently the one-loop effective action
\begin{equation}
 \Gamma^{(1)}_{\mathrm{real\, boson}}
 =\frac12\log\det D=\frac12\Tr\log D\,.
 \label{eq:boson-det}
\end{equation}
The operator depends on the background fields in an arbitrarily non-linear way: Differentiating this determinant with respect to them generates external insertions. For a Majorana fermion this procedure gives a Pfaffian. Since our focus is on a CP-even term of the effective action, we ignore the sign and write this contribution using a squared first-order operator as
\begin{equation}
 \Gamma^{(1)}_{\mathrm{Majorana}}
 =-\frac12\Tr\log\slashed D
 =-\frac14\Tr\log\slashed D^{2}\,.
 \label{eq:majorana-det}
\end{equation}
Gauge fixing adds ghost determinants. Some ghosts are commuting and some anticommuting; reducible gauge symmetries have additional ghosts for ghosts, whose net signs and multiplicities must be carefully included. We will collectively denote all these contributions as
\begin{equation}
 \Gamma^{(1)}=\frac12\STr\log D\,.
 \label{eq:superdet}
\end{equation}
In the Schwinger proper-time formalism, one can write the effective action by using an integral representation of the logarithm, which gives
\begin{equation}
 \Gamma^{(1)}=-\frac12\int_0^\infty\frac{\dd t}{t}\STr \mathrm{e}^{-\pi tD}\,.
 \label{eq:gamma-proper}
\end{equation}

In the situation at hand, we have a factorized circle in the eleven-dimensional spacetime, hence our 11d differential operator $D$ acting on the $m$-modes splits as 
\be
D=\mathrm{e}^{2\phi/3}\left(\widetilde{D}+\frac{m^2}{R^2}\right)\,,
\ee
with $\widetilde{D}$ the differential operator acting on fields propagating on the 10d space $X$. Consequently, redefining $t\to \mathrm{e}^{-2\phi/3} t$, Eq.~\eqref{eq:gamma-proper} becomes 
\begin{equation}
 \Gamma^{(1)}=-\frac12\int_0^\infty\frac{\dd t}{t}\sum_{m\in\mathbb Z}\mathrm{e}^{-\pi t\frac{m^2}{R^2}} \STr \mathrm{e}^{-\pi t\widetilde{D}}\,,
 \label{eq:theta}
\end{equation}
where the infinite sum originates from the circle part of the trace.

The operator $\widetilde{D}$ appearing in Eq.~\eqref{eq:theta} is a non-negative second-order elliptic one, acting on sections of a vector bundle over the compact 
Riemannian manifold $X$. Its integral kernel is defined as \cite{Vassilevich:2003xt}
\begin{equation}
 K_{\widetilde{D}}(t;x,x')=\sum_n \mathrm{e}^{-\pi t\lambda_n}\psi_n(x)\psi_n(x')^\dagger\,,
\end{equation}
where $\{\psi_n(x)\}_n$ is an orthonormal set of eigenfunctions of $\widetilde{D}$ with eigenvalues $\lambda_n$,\footnote{The spectrum of $\widetilde{D}$ need not be discrete. For a continuous spectrum, the sum must be replaced by an integral. For example, for a scalar field in 10d flat space, $\widetilde{D}=-\partial^2$ and thus $(2\pi)^{10}K_{\widetilde{D}}(t;x,x)=\int\dd^{10}p \,\mathrm{e}^{-\pi tp^2}=t^{-5}$.} and we have suppressed possible bundle indices. The kernel is used to obtained an integral representation of the trace in Eq.~\eqref{eq:theta}. Indeed, one has
\begin{equation}
 \STr \mathrm{e}^{-\pi t\widetilde{D}}
 =\int_X \,{\rm tr} K_{\widetilde{D}}(t;x,x)\, \dd^{10}x\,,
 \label{eq:heat-trace}
\end{equation}
where the lower-case ${\rm tr}$ contracts the finite-dimensional fiber indices (if any). For a scalar function $f(x)$, the weighted version of the trace, which we will need in the following, takes the form
\begin{equation}
 \STr\bigl(f \mathrm{e}^{-\pi t\widetilde{D}}\bigr)
 =\int_X \,f(x){\rm tr} K_{\widetilde{D}}(t;x,x)\, \dd^{10}x\,.
 \label{eq:smeared}
\end{equation}

The diagonal kernel has a small-$t$ expansion in local curvature tensors and their covariant derivatives, probing the UV regime. Consequently, one has for $t\to0$ the asymptotic expansion
\begin{equation}
 \STr\bigl(f \mathrm{e}^{-\pi t\widetilde{D}}\bigr)
 \sim\sum_{j=0}^{\infty}t^{j-5}\int_X\, a_{2j}(f,\widetilde{D})\, \dd^{10}x\,,
 \label{eq:heat-expansion}
\end{equation}
where the subscript in the coefficients indicates the number of derivatives in the local invariant. On a closed smooth manifold the expansion has only integer powers, starting from $-5$. Therefore, at ten derivatives, the relevant coefficient is $a_{10}$, which corresponds to the $t$-independent term, and hence it factors out of the Schwinger integral. For Eq.~\eqref{eq:theta}, this yields
\be\label{Eq:UndiffGamma}
\Gamma^{(1)}|_{\partial^{10}}=-\frac{1}{2}\,\mathcal{J}_0\int_X\,a_{10}(1,\widetilde{D})\, \dd^{10}x\,.
\ee

As mentioned in Section \ref{sec:Idea}, inserting the dilaton amounts to differentiating the one-loop functional \eqref{eq:gamma-proper} with respect to its background source. Upon an appropriate regularization of the Schwinger integral both in the UV ($t\to0$) and in the IR ($t\to\infty$), to be discussed in Section \ref{sec:Dyn}, we are led to compute $\delta_\phi\STr \mathrm{e}^{-\pi t D}=-\pi t \STr\left(\delta_\phi D\mathrm{e}^{-\pi t D}\right)$ under a general fluctuation $\phi(x)=\langle\phi\rangle+\varphi(x)$.\footnote{Since $D$ and $\delta D$ in general do not commute, it is false that $\delta \mathrm{e}^{-\pi tD}=-\pi t\delta D\mathrm{e}^{-\pi tD}$ as an operator identity. The correct first-order identity is Duhamel's formula:
\[
 \delta \mathrm{e}^{-\pi tD}
 =-\pi\int_0^t\,
       \mathrm{e}^{-\pi(t-u)D}\,\delta D\,\mathrm{e}^{-\pi uD}\dd u\,.
\]
However, taking the trace and using cyclicity makes the integrand independent of $u$:
\[
 \delta\Tr \mathrm{e}^{-\pi tD}
 =-\pi t\Tr\bigl(\delta D\,\mathrm{e}^{-\pi tD}\bigr)\,.
\]
} 
From this variation we can easily isolate the part that is sourced by the radius $R$.  We obtain
\begin{align}\label{Eq:Master}
\begin{split}
    \delta_\phi\STr \mathrm{e}^{-\pi t D}&=2\pi t\sum_{m\in\mathbb{Z}}\frac{m^2}{R^2} \mathrm{e}^{-\pi t\frac{m^2}{R^2}} \STr\left(\varphi \mathrm{e}^{-\pi t \widetilde{D}}\right)\\[0.5em]
    &\quad -\frac{2}{3}\pi t \STr\left(\varphi D\mathrm{e}^{-\pi t D}\right)+F_t[\nabla\varphi(x)]\,,
\end{split}
\end{align}
where the first term, in which we have rescaled $t\to \mathrm{e}^{-2\langle\phi\rangle/3} t$ after evaluating the functional derivative at $\phi(x)=\langle\phi\rangle$, is indeed the one coming from variations of the circle size. When plugged into the Schwinger integral \eqref{eq:gamma-proper} and restricted to ten derivatives, this term simply gives
\be
-\frac{1}{2}\,\mathcal{J}_1\int_X \,a_{10}(\varphi,\widetilde{D})\, \dd^{10}x\,.
\ee
The second term in \eqref{Eq:Master}, instead, originates from variations of the overall factor of $\mathrm{e}^{-2\phi/3}$ in the 11d metric multiplying the Type-IIA string frame metric (i.e.~the conversion factor between the string and the 11d-Planck lengths). Note that it can be written as $\frac{2}{3}t\partial_t\STr\left(\varphi \mathrm{e}^{-\pi t D}\right)$.
Hence the regulated Schwinger integral converts it into a boundary term
\be
\frac{1}{3}\left[\sum_{m\in\mathbb Z}\mathrm{e}^{-\pi t\frac{m^2}{R^2}}\STr\left(\varphi \mathrm{e}^{-\pi t \widetilde{D}}\right)|_{t\to0}-\sum_{m\in\mathbb Z}\mathrm{e}^{-\pi t\frac{m^2}{R^2}}\STr\left(\varphi \mathrm{e}^{-\pi t \widetilde{D}}\right)|_{t\to\infty}\right]\,,
\ee
where we have again rescaled $t\to \mathrm{e}^{-2\langle\phi\rangle/3} t$. With an IR cutoff for the KK mass (see Section \ref{sec:Dyn}), the second term above vanishes. The first term, instead, gives a UV divergence of order $\frac{1}{\sqrt{t}}$,\footnote{Strictly speaking, this term contains several divergent powers, $t^{-n-1/2}$, with $n$ an integer ranging from $0$ to $5$. But, as we will see in Section \ref{sec:Kin}, except the one for $n=0$, all the others cancel when we choose for $X$ a compact Calabi--Yau fivefold.} which can be removed by Poisson resumming the KK-mode sum and restricting it to non-zero winding modes (see Section \ref{sec:Dyn}).

Finally, the last piece in Eq.~\eqref{Eq:Master} collects all terms depending on derivatives of the dilaton, which generally arise because a position-dependent dilaton changes connections and curvatures in the kinetic operators. More explicitly:
\be\label{Eq:Ft}
F_t[\nabla\varphi]=-\pi t \sum_{m\in\mathbb Z}\mathrm{e}^{-\pi t\frac{m^2}{R^2}}\STr\left(\cO[\nabla\varphi]\mathrm{e}^{-\pi t\widetilde{D}}\right)\,,
\ee
where $\cO[\nabla\varphi]$ is a second-order differential operator on $X$, containing one or two derivatives acting on $\varphi$,\footnote{Terms containing one $\nabla\varphi$ and one KK momentum are killed by the KK-mode sum, because they are odd under $m\to-m$.} and, as usual, we have rescaled $t\to \mathrm{e}^{-2\langle\phi\rangle/3} t$. To deal with its proper-time integral, consider the family of operators $\{\widetilde{D}+\lambda\cO[\nabla\varphi]\}_\lambda$ and differentiate $\STr(\mathrm{e}^{-\pi t (\widetilde{D}+\lambda\cO[\nabla\varphi])})$ with respect to $\lambda$. Using \eqref{eq:heat-expansion} with $f=1$, we get
\be
\STr\left(\cO[\nabla\varphi]\mathrm{e}^{-\pi t \widetilde{D}}\right)\sim-\frac{1}{\pi}\sum_{j=0}^{\infty}t^{j-6}\int_X \,a_{2j}(\nabla\varphi,\widetilde{D})\,\mathrm{d}^{10}x\,,
\ee
where we defined $a_{2j}(\nabla\varphi,\widetilde{D})=\frac{\rm d}{\rm d\lambda}a_{2j}(1,\widetilde{D}+\lambda\cO[\nabla\varphi])|_{\lambda=0}$. Therefore, plugging \eqref{Eq:Ft} into the Schwinger integral \eqref{eq:gamma-proper} and restricting to ten derivatives gives
\be
-\frac{1}{2}\,\mathcal{J}_0\int_X \,a_{10}(\nabla\varphi,\widetilde{D})\,\mathrm{d}^{10}x\,,
\ee
where $a_{10}(\nabla\varphi,\widetilde{D})$ contains derivatives of the dilaton contracted with globally defined local tensors for a total of ten derivatives.

All in all, we found for the one-dilaton/five-graviton one-loop effective action
\be\label{Eq:SourcedEffAct}
\delta_\phi\Gamma^{(1)}|_{\partial^{10}}=-\frac{1}{2}\left[\mathcal{J}_0\int_X \,a_{10}(\nabla\varphi,\widetilde{D})\,\mathrm{d}^{10}x+\mathcal{J}_1\int_X \,a_{10}(\varphi,\widetilde{D})\,\mathrm{d}^{10}x\right]\,,
\ee
which precisely reproduces the structure of the dimensionally-reduced amplitude $2\pi R \mathcal{A}|_{5h1\varphi}^{\partial^{10}}$ in Eq.~\eqref{Eq:AlmostFact}, as predicted by the 11d-superparticle approach.

Now that we have split the problem into kinematics (computing heat-kernel coefficients) and dynamics (computing regulated Schwinger integrals), let us start by the first task in Section \ref{sec:Kin}; we will then do the second task in Section \ref{sec:Dyn}. Throughout, we are going to neglect the terms with derivatives of $\varphi$, and concentrate exclusively on the second piece of \eqref{Eq:SourcedEffAct}.

\subsection{The local index theorem on Calabi--Yau fivefolds}\label{sec:Kin}

The massless eleven-dimensional supergravity multiplet consists of a metric, a three-form potential $C_3$, and a Majorana gravitino $\psi$. The bosonic operators are the appropriate Hodge or Lichnerowicz Laplacians; the fermionic operators are Dirac squares, with the required twist for the vector-spinor. Denote by $\mathcal T_E(t)=\Tr\, \mathrm{e}^{-\pi tD_E}$ the heat traces corresponding to the (CP-even) quadratic determinants of such operators, where $E$ labels the vector bundle the corresponding field is a section of. The weighted combination inside the common $-\frac12\STr \mathrm{e}^{-\pi t D}$ in Eq.~\eqref{eq:gamma-proper} is
\begin{align}
 \mathcal T_{\mathrm{grav}}
  &=\mathcal T_{\Sym^2T^*Y}-2\mathcal T_{T^*Y}\,,
       \label{eq:grav-ghost}\\[0.5em]
 \mathcal T_{C_3}
  &=\mathcal T_{\Lambda^3T^*Y}-2\mathcal T_{\Lambda^2T^*Y}
           +3\mathcal T_{T^*Y}-4\mathcal T_{\id}\,,
       \label{eq:form-ghost}\\[0.6em]
 \mathcal T_{\psi}
  &=-\tfrac12\mathcal T_{T^*Y\otimes S_Y}
           +\tfrac32\mathcal T_{S_Y}\,,
       \label{eq:gravitino-ghost}
\end{align}
where $Y=X\times S^1$, $T^*Y$ and $S_Y$ its cotangent and spin bundle respectively. For the graviton, the trace part of the metric is included in $\Sym^2T^*Y$, whereas a complex anticommuting vector ghost supplies the contribution $-2\mathcal T_{T^*Y}$. For a $p$-form, the gauge symmetry $A_p\to A_p+\dd\Lambda_{p-1}$ is reducible, because $\Lambda_{p-1}$ itself has a gauge redundancy. Accounting for the whole gauge complex gives $\sum_{j=0}^{p}(-1)^j(j+1)\mathcal T_{\Lambda^{p-j}T^*Y}$
which, for $p=3$, yields \eqref{eq:form-ghost}. The multiplicity $j+1$ includes the ghost and gauge-fixing partners at the corresponding level. For the gravitino, the first term in \eqref{eq:gravitino-ghost} follows from the Majorana factor in \eqref{eq:majorana-det}. Local-supersymmetry gauge fixing contributes the net superghost coefficient $+3/2$ in this squared-operator notation (the ghost sector has the determinant weight of three commuting Majorana spinors \cite{Tong:2014era}). As a sanity check, one can immediately verify that the weighted sum of the ranks of the bosonic bundles \eqref{eq:grav-ghost}, \eqref{eq:form-ghost} equals the corresponding sum for the fermionic bundles \eqref{eq:gravitino-ghost}, and amounts to $128$, the correct number of physical states of a given statistic.

Dimensionally reducing on the $S^1$, the bosonic bundles decompose as follows
\begin{align}
 T^*Y&=T^*X\oplus\id\,,\\[0.4em]
 \Sym^2T^*Y&=\Sym^2T^*X\oplus T^*X\oplus\id\,,\\[0.5em]
 \Lambda^pT^*Y&=\Lambda^pT^*X\oplus\Lambda^{p-1}T^*X\,,
\end{align}
whereas the eleven-dimensional spinor bundle restricts to the Dirac ten-dimensional spinor bundle $S$, and
\begin{equation}
 T^*Y\otimes S_Y=(T^*X\otimes S)\oplus S\,.
\end{equation}
Denoting by $\widetilde{\mathcal{T}}_E(t)=\Tr \mathrm{e}^{-\pi t\widetilde{D}_E}$ the 10d heat trace, the full supertrace to be plugged in Eq.~\eqref{eq:theta} gives
\begin{equation}
 \STr \mathrm{e}^{-\pi t \widetilde{D}}=\widetilde{\mathcal{T}}_{\Sym^2}(t)+\widetilde{\mathcal{T}}_{\Lambda^3}(t)-\widetilde{\mathcal{T}}_{\Lambda^2}(t)-2\widetilde{\mathcal{T}}_\id(t)
          -\frac12\widetilde{\mathcal{T}}_{T^*\otimes S}(t)+\widetilde{\mathcal{T}}_S(t)\,,
 \label{eq:base-combination}
\end{equation} 
where we see that the vector traces from the graviton and three-form sectors cancel between them.

So far we did not use any special assumption on the geometry of $X$. Now, if we take for $X$ a compact Calabi--Yau fivefold, it is more appropriate to use the Dolbeault complex. Hence we define
\begin{equation}
 \widetilde{\mathcal{T}}_{p,q}(t)=\Tr_{\Omega^{p,q}(X)}\mathrm{e}^{-2\pi t\Delta_{\bar\partial}}\,,
 \label{eq:Hpq}
\end{equation}
where we have used that, on a K\"ahler manifold, the Hodge Laplacian obeys $\widetilde{D}=2\Delta_{\bar\partial}$. The metric, the complex structure, and the top holomorphic form on $X$ are parallel and they provide bundle maps, which in turn induce the following heat-trace identities
\begin{align}
 \widetilde{\mathcal{T}}_{\Lambda^p}&=\sum_{a+b=p}\widetilde{\mathcal{T}}_{a,b}\,,\label{eq:forms-map}\\[0.3em]
 \widetilde{\mathcal{T}}_S&=\sum_{q=0}^5\widetilde{\mathcal{T}}_{0,q}\,,\label{eq:spin-map}\\[0.3em]
 \widetilde{\mathcal{T}}_{T^*\otimes S}&=\sum_{q=0}^5\bigl(\widetilde{\mathcal{T}}_{1,q}+\widetilde{\mathcal{T}}_{4,q}\bigr)\,,
                  \label{eq:vspin-map}\\[0.3em]
 \widetilde{\mathcal{T}}_{\Sym^2}&=\widetilde{\mathcal{T}}_{1,1}+\widetilde{\mathcal{T}}_{4,1}+\widetilde{\mathcal{T}}_{1,4}-\widetilde{\mathcal{T}}_{2,0}-\widetilde{\mathcal{T}}_{0,2}\,.
                  \label{eq:sym-map}
\end{align}
Here we have used that the spin bundle on a general K\"ahler manifold is $S\simeq\bigoplus_q\Omega^{0,q}\otimes K^{1/2}$ with $K$ the canonical bundle, and we have worked in K-theory to make sense of the subtractions of the antisymmetric two-tensors made in Eq.~\eqref{eq:sym-map}. In addition, complex conjugation, Hodge duality, and wedging by the top holomorphic form yield
\begin{equation}
 \widetilde{\mathcal{T}}_{p,q}=\widetilde{\mathcal{T}}_{q,p}=\widetilde{\mathcal{T}}_{5-p,5-q}\,,\qquad
 \widetilde{\mathcal{T}}_{0,q}=\widetilde{\mathcal{T}}_{0,5-q}\,.
 \label{eq:heat-symmetries}
\end{equation}
Plugging \eqref{eq:forms-map} through \eqref{eq:sym-map} into \eqref{eq:base-combination} and using \eqref{eq:heat-symmetries}, we finally arrive at
\be
  \STr \mathrm{e}^{-\pi t \widetilde{D}}=\sum_{q=0}^5(-1)^q \,\widetilde{\mathcal{T}}_{1,q}(t)\,.
 \label{eq:index-trace}
\ee
Thus, thanks to the Calabi--Yau assumption, the full field-and-ghost trace has become the alternating heat trace of the Dolbeault complex with coefficients in the holomorphic cotangent bundle.

Only zero modes contribute in the alternating trace \eqref{eq:index-trace}, as states with non-zero eigenvalues cancel out.\footnote{Let $Q=\bar\partial+\bar\partial^\dagger$. This operator changes the parity of $q$ and squares to $\Delta_{\bar\partial}$. On an eigenspace with eigenvalue $\lambda\neq0$, it maps even and odd states bijectively: Its inverse on that eigenspace is $Q/\lambda$.} Therefore,
\begin{equation}
  \STr \mathrm{e}^{-\pi t \widetilde{D}}=\sum_{q=0}^5(-1)^qh^{1,q}
       =\chi(X,\Omega^1)\,,
 \label{eq:globalindex}
\end{equation}
showing that this quantity is an index and hence is independent of $t$. The Hirzebruch-Riemann-Roch theorem indeed gives
\begin{equation}
 \chi(X,\Omega^1)=\int_X\Td(T^{1,0}X)\ch(T^{*1,0}X)=-\frac{1}{24}\int_Xc_5(T^{1,0}X)=-\frac{\chi(X)}{24}\,,
 \label{eq:HRR}
\end{equation}
where we have used that $c_1(X)=0$ and that the top Chern form of the holomorphic tangent bundle is the Euler form $E^{(10)}(x)$. This produces a term in the one-loop effective action which vanishes in perturbation theory around flat space: Being it topological, and hence locally a total derivative, it does not correspond to any local graviton vertex and contributes no scattering amplitudes. To find Sen's non-trivial result,\footnote{Strictly speaking, in \cite{Sen:2026xfy} Sen inferred \eqref{Eq:SenCoupl} from inserting a zero-momentum dilaton on the torus and extracting the Euler characteristic of the target space of the sigma model. Here, we actually derive \eqref{Eq:SenCoupl} from the spacetime perspective, by inserting a non-constant dilaton in the supergravity amplitude.} we must insert a dilaton with non-zero momentum, i.e.~consider the weighted version of the heat trace.

Since $\varphi(x)$ is a smooth real function, every bundle map used above commutes with it. Thus the same passages that led to Eq.~\eqref{eq:index-trace} apply to the weighted heat trace, yielding
\be
\STr\left(\varphi \mathrm{e}^{-\pi t \widetilde{D}}\right) =\sum_{q=0}^5(-1)^q\Tr_{\Omega^{1,q}}
                  \bigl(\varphi \mathrm{e}^{-2\pi t\Delta_{\bar\partial}}\bigr)\,.
 \label{eq:weighted-index}
\ee
However, since $\bar\partial\varphi(x)\neq0$, the cancellation argument that made \eqref{eq:globalindex} independent of $t$ does not apply to \eqref{eq:weighted-index}. So this weighted trace is not in general an index at finite $t$. Fortunately, the local index theorem comes to rescue: It states that the small-$t$ expansion of the weighted heat trace takes the following form \cite{Dai}
\be
\STr\left(\varphi \mathrm{e}^{-\pi t \widetilde{D}}\right)\stackrel{t\to0}{=}\int_X\varphi(x)\,[\Td(T^{1,0}X)\ch(T^{*1,0}X)]_{10}+O(t)\,.
\ee
All the potentially divergent lower powers of $t$ remarkably cancel, whereas higher powers of $t$ contain terms with more than ten derivatives. This means that the coefficient $a_{10}(\varphi,\widetilde{D})$ that appears in our final result for the effective action, \eqref{Eq:SourcedEffAct}, is
\be\label{Eq:KinFin}
\int_X\, a_{10}(\varphi,\widetilde{D})\,\mathrm{d}^{10}x=-\frac{1}{24}\int_X\varphi(x)\,\mathcal{E}^{(10)}(x)\,\mathrm{d}^{10}x\,.
 \label{eq:a10-HRR}
\ee

\subsection{The logarithmic threshold from the Kaluza--Klein tower}\label{sec:Dyn}

Here we finally deal with the computation of the Schwinger proper time integrals appearing in Eq.~\eqref{Eq:SourcedEffAct}. Since, as mentioned, $\mathcal{J}_1=\frac{\partial \mathcal{J}_0}{\partial \log(R)}$, it will suffice to compute $\mathcal{J}_0$:
\be
\mathcal{J}_0=\int_0^\infty\frac{{\rm d}t}{t}\sum_{m\in\mathbb{Z}}\mathrm{e}^{-\pi t\frac{m^2}{R^2}}\,.
\ee
This quantity contains both a UV ($t\to0$) and a IR ($t\to\infty$) divergence, which need to be suitably removed in order to extract the physical finite part of the integral. The renormalization prescription which we are going to use is to hold the string scale $\alpha'$ fixed.

The IR divergence, which is of logarithmic type, is exclusively due to the KK zero-mode, and thus can be immediately removed by inserting a non-zero IR cutoff $\mu$ for the KK mass (the mass of the D0-brane from the string perspective). Since, as said, the string scale is held fixed, $\mu$ as well as $R$ are understood as the mass cutoff and the circle radius respectively as measured in string units. Therefore, we are led to compute the IR-regularized version of $\mathcal{J}_0$, namely
\be
\mathcal{J}_0(\mu)=\int_0^\infty\frac{{\rm d}t}{t}\sum_{m\in\mathbb{Z}}\mathrm{e}^{-\pi t\left(\frac{m^2}{R^2}+\mu^2\right)}\,.
\ee
Upon Poisson resummation, the UV divergence is entirely due to the zero-winding sector, as in the one-loop computation of the $R^4$ interaction in compactified 11d supergravity~\cite{Green:1997as,Russo:1997mk}. To isolate the contribution from non-zero windings, we subtract the zero-winding term and obtain
\be
\mathcal{J}_0(\mu)|_{\rm UV-reg}=R\int_0^\infty\frac{{\rm d}\hat{t}}{\sqrt{\hat{t}}}\sum_{w\in\mathbb{Z}\atop w\neq0}\mathrm{e}^{-\pi\left(\hat{t} w^2 R^2+\frac{\mu^2}{\hat{t}}\right)}=\sum_{w\in\mathbb{Z}\atop w\neq0}\int_0^\infty\frac{{\rm d}\hat{t}}{\sqrt{\hat{t}}}\mathrm{e}^{-\pi\left(\hat{t} w^2+\frac{(\mu R)^2}{\hat{t}}\right)}\,,
\ee
where $w$ labels the winding modes, $\hat{t}=1/t$, and in the last step we switched sum and integral thanks to regularity and did a trivial change of variable. The computation is now straightforward and gives
\be
\mathcal{J}_0(\mu)|_{\rm UV-reg}=2\sum_{w=1}^\infty\frac{\mathrm{e}^{-2\pi w \mu R}}{w}=-2\log\left(1-\mathrm{e}^{-2\pi \mu R}\right)\,,
\ee
which, in the small-IR-cutoff limit, reads
\be
\mathcal{J}_0(\mu)|_{\rm UV-reg}\stackrel{\mu\to0}{=}-2\log(2\pi\mu R)+\cO(\mu)\,.
\ee
According to our renormalization scheme, we subtract the quantity $-2\log(2\pi\mu)$ and then send $\mu\to0$. The finite, physical result is\footnote{A similar relation between logarithmic thresholds and finite one-loop contributions arising from insertions of compact loop momenta was recently observed in the context of D3-brane effective actions at order $(\alpha')^2$~\cite{Compagnin:2026yal,Compagnin:2026djh}.}
\be\label{Eq:DynFin}
\mathcal{J}_0^{\rm fin.}=-2\log(R)\qquad\Longrightarrow\qquad\mathcal{J}_1^{\rm fin.}=-2\,.
\ee
Recalling that $\log(R)=\langle\phi\rangle$ and using \eqref{Eq:UndiffGamma}, \eqref{Eq:SourcedEffAct}, \eqref{eq:globalindex}, \eqref{eq:HRR}, \eqref{Eq:KinFin}, and \eqref{Eq:DynFin}, the sector of the Type-IIA, ten-derivative, one-loop effective action that contains a single dilaton plus gravity is
\be\label{Eq:Final}
\left(\Gamma^{(1)}+\delta_\phi\Gamma^{(1)}\right)|_{\partial^{10}}=-\frac{1}{24}\int_X\phi(x)\,\mathcal{E}^{(10)}(x)\, \mathrm{d}^{10}x+\langle\phi\rangle\int_X \,a_{10}(\nabla\varphi,\widetilde{D})\, \dd^{10}x\,.
\ee
The first term indeed coincides with the Type IIA version of Sen's coupling \eqref{Eq:SenCoupl}, whereas in the second term the dilaton only appears differentiated, and finding an explicit local expression for it in terms of curvature tensors is left to future work.

\subsection{Dilaton derivatives and the choice of background}

We would like to end this Section with a couple of concluding observations. First a trivial one. We have been neglecting terms containing derivatives of the dilaton, e.g.~couplings schematically of the form $R^4\nabla\nabla\phi$, which we expect to be generally present. Integration by parts can obviously convert such terms into couplings where the dilaton appears undifferentiated. However, the latter will never be like Sen's coupling, because the undifferentiated dilaton will necessarily multiply a total-derivative expression (which, when considered alone, integrates to zero over $X$).

Second, let us say a few words about the background choice for the 10d spacetime $X$ we have been working with. Our final result \eqref{Eq:Final} is in principle the complete Type IIA one-loop effective action at ten derivatives in the one-dilaton plus gravity sector, modulo couplings which vanish when evaluated on a compact Calabi--Yau fivefold. That being said, what are we actually missing? Since we are focusing on a trivial background for the four-form and the KK vector, the leading Einstein equations give
\be\label{Eq:EOM}
R_{\mu\nu}+2\nabla_\mu\nabla_\nu\phi=0\,,
\ee
where $R_{\mu\nu}$ is the Ricci tensor of the 10d spacetime. Our chosen $X$ is Ricci-flat, so we are certainly missing terms proportional to the 10d Ricci tensor. But \eqref{Eq:EOM} tells us that, by a suitable field redefinition, those terms can be traded for couplings containing derivatives of the dilaton, which are taken into account in \eqref{Eq:Final}. However, there may be couplings which contain no Ricci tensors, but are nevertheless still invisible to our background, because they vanish for K\"ahler metrics. While the K\"ahler condition for $X$ does not pose restrictions on the ten-dimensional effective action, maximal supersymmetry of Type IIA string theory forbids counterterms of the schematic form $D^2R^4+R^5$ \cite{Edison:2022jln}. This supports the claim that the Sen coupling is the only one-loop ten-derivative term containing gravity and a single undifferentiated dilaton field.

\section{Discussion and outlook}\label{sec:Discussion}

\subsection{The Type IIB limit of M-theory on a two-torus}

The spacetime origin of the Type IIB version of Sen's coupling appears to be more mysterious, at least as seen from the 11d perspective.

Let us consider 11d supergravity compactified on a two-torus in the limit of vanishing volume. The duality between M-theory on a two-torus and Type IIB string theory on a circle gives~\cite{Green:1997di,Green:1999pu}
\be\label{Eq:F/M}
\cV_2=\mathrm{e}^{\frac{\langle\phi\rangle}{3}}r^{-4/3}\,,\qquad\qquad \frac{\ell_M}{\ell_s}=\left(\cV_2\mathrm{e}^{\langle\phi\rangle}\right)^{\frac{1}{4}}\,,
\ee
where $\cV_2$ is the torus volume in 11d-Planck-length ($\ell_M$) units and $r$ the radius of the Type IIB tenth direction in the string frame and in string ($\ell_s$) units. The analog of the $\mathcal{J}_0$ Schwinger proper-time integral in this case will read
\be\label{Eq:IIBJ0}
\mathcal{J}_0=\int_0^\infty\frac{{\rm d}t}{\sqrt{t}}\sum_{{\bf m}\in\mathbb{Z}^2}\mathrm{e}^{-\pi t \frac{|m_2-\tau m_1|^2}{{\rm Im}\tau\,\cV_2}}\,,
\ee
where we expressed the metric of a two-torus in terms of its complex structure $\tau=C_0+{\rm i}\mathrm{e}^{-\phi}$, the Type IIB axiodilaton.\footnote{Recall that, in this case, the exponential of the dilaton is the ratio between the 11th and the 10th circle sizes, thus inserting the dilaton amounts to taking a difference of log derivatives of \eqref{Eq:IIBJ0}. Nevertheless, it is immediate to see that this operation will bring down one power of $t$, as in the Type IIA case.} As before, the integral is UV divergent (the integrand behaves as $t^{-3/2}$ for $t\to0$). On the contrary, the IR divergence, due to the zero-KK-mode sector, is now power-like, instead of logarithmic. Let us again insert an IR regulator $\mu$ (in 11d units) and perform a Poisson resummation. We get, after eliminating the zero-winding sector for UV regulation,\footnote{In any case, the UV divergence is killed by the Type IIB limit $\cV_2\to0$.}
\begin{align}
    \mathcal{J}_0(\mu)|_{\rm UV-reg}&=\sqrt{\cV_2}\sum_{{\bf w}\in\mathbb{Z}^2\atop {\bf w\neq0}}\int_0^\infty\frac{{\rm d}\hat{t}}{\sqrt{\hat{t}}}\,\exp\left[-\pi\left(\hat{t} \frac{|w_2+\tau w_1|^2}{{\rm Im}\tau}+\frac{\mu^2 \cV_2}{\hat{t}}\right)\right]\nonumber\\[0.5em]
    &=\sqrt{\cV_2{\rm Im}\tau}\sum_{{\bf w}\in\mathbb{Z}^2\atop {\bf w\neq0}}\frac{\mathrm{e}^{-2\pi\mu\sqrt{\frac{\cV_2}{{\rm Im}\tau}}|w_2+\tau w_1|}}{|w_2+\tau w_1|}\,,
\end{align}
where in the second step we have performed the integral. The above expression has an elegant small-$\mu$ expansion:
\be
\mathcal{J}_0(\mu)|_{\rm UV-reg}\stackrel{\mu\to0}{=}\frac{1}{\mu}+\sqrt{\cV_2}E_{1/2}(\tau,\bar\tau)+\cO(\mu)\,,
\ee
where $E_{1/2}(\tau,\bar\tau)$ denotes the analytic continuation to $s=1/2$ of the non-holomorphic Eisenstein series $E_s(\tau,\bar\tau)$ in the normalization of~\cite[Eqs.~(1.13) and (4.19)]{Green:2008bf}. Recalling that in the 9d action we have an overall factor of the 11d Planck length $\ell_M$, converting the above equation to string length $\ell_s$, removing the divergent term $\ell_M/(\ell_s\mu)=1/\mu^{(s)}$, with $\mu^{(s)}$ the string-frame IR cutoff, and sending $\mu^{(s)}$ to zero, we get
\be
\mathcal{J}_0^{\rm fin.}=\frac{\mathrm{e}^{\langle\phi\rangle/2}}{r} E_{1/2}(\tau,\bar\tau)\,,
\ee
where we have used \eqref{Eq:F/M}. This quantity vanishes when taking the 10d Type IIB limit $r\to\infty$.\footnote{Strictly speaking, also the IR-divergent term vanishes, if one takes the limit $r\to\infty$ before the limit $\mu^{(s)}\to0$.}

In their discussion of higher-derivative corrections to the supersymmetry transformations, the authors of \cite{Green:2008bf} included a schematic $D^2R^4$ interaction in nine dimensions with the same factor $r^{-1}E_{1/2}(\tau,\bar\tau)$. For a constant dilaton, the corresponding four-graviton matrix element is proportional to $s+t+u$ and hence vanishes on shell~\cite{Green:1999pu}.

This discussion suggests that the Type IIB Sen coupling does not originate from a 11d loop computation analogous to the one we used here for Type IIA. It would therefore be very interesting to clarify its spacetime origin. We leave this task to future work.

\subsection{T-duality and couplings to the Neveu--Schwarz three-form} 

The IIB coupling with the sign opposite to that of IIA is necessary in order for both theories to yield the same 9d action upon circle reduction. In fact, this requirement suggests a completion of the coupling with the Neveu--Schwarz (NS) three-form $H$. We will stay in the NS sector with constant dilaton, and will not discuss here further couplings involving Ramond--Ramond (RR) fields or derivatives of the dilaton.

Let us consider the coupling \eqref{Eq:SenCoupl} in a circle-fibered background of constant radius
\begin{equation}
    \dd s^2 = \eta_{\alpha \beta} e^{\alpha} e^{\beta} +\eta^2,\qquad\eta= \dd \psi + \mathcal{A}.
\end{equation}
Denoting the isometry generator $k= \partial_\psi$, one has that the Lie derivative $\mathcal{L}_k E^{(10)} = 0$ and hence $\dd (\iota_k E^{(10)}) = \dd E^{(9)} = 0$.  Decomposing the curvature into horizontal and vertical parts
\begin{equation}
    \mathcal R^{(10)\,\alpha\beta}=\mathcal R^{\alpha\beta}+\mathcal R_1^{\alpha\beta}\wedge\eta,\qquad\mathcal R^{(10)\,\alpha\,10}=\mathcal R^\alpha+\mathcal R_1^\alpha\wedge\eta,
\end{equation}
we have
\begin{equation}\label{eq:E9}
     E^{(9)}=-\frac{1}{(2\pi)^5\,2^4\,4!}
 \epsilon_{\a_1\cdots \a_{9}}
 \cR^{\a_1 \a_2}\wedge\cR^{\a_3 \a_4} \wedge\cR^{\a_5 \a_6}\wedge (\cR^{\a_7 \a_8} \wedge \cR_1^{\a_9} + 4 \cR^{\a_7}\wedge \cR_1 ^{\a_8 \a_9})  \,,
\end{equation}
where indices $\a, \b = 1, \ldots,9$. The minus sign follows from contracting the last fiber leg past a nine-form.
This expression is at least quadratic in powers of the curvature of the circle fibration given by $T=\dd \mathcal{A}$. Note that \eqref{eq:E9} is written in terms of components of the 10d Riemann tensor which also contain powers of $T$. This reduction is the same for IIA and IIB couplings. However, the 9d results are very different, and not only due to the sign: in IIA, $\cA$ is a part of an $SL(2)$ doublet, while in IIB it is a singlet. The full 9d action should contain both couplings with a relative minus sign between the singlet and the doublet parts.\footnote{We are not discussing here the completion of the doublet part that requires the inclusion of the 10d RR sector.}

A natural expectation for obtaining a T-duality invariant in the NSNS sector is to promote Sen's coupling, \eqref{Eq:SenCoupl}, to incorporate a connection with torsion, namely $\Omega_+=\Omega+\fft12\mathcal H$ with $\mathcal H^{ab}=H_c{}^{ab}e^c$. Note that the sign in the torsion part is not important since $\mathrm{d}H=0$ implies $R(\Omega_+)_{abcd}=R(\Omega_-)_{cdab}$, which gives
 \be
 E^{(10)}(\Omega_+)
 = E^{(10)} (\Omega_-) = E^{(10)}(\Omega) + {\rm d} G^{(9)},
 \ee
where $G^{(9)}$ is globally defined. For the reduction, let
\begin{equation}
    T_\pm=T\pm\widetilde{T},\qquad\omega_+^{\alpha\beta}=\omega_B^{\alpha\beta}+\fft12h_\gamma{}^{\alpha\beta}e^\gamma,
\end{equation}
where $\omega_B$ is the Levi-Civita connection on the base and
\begin{equation}
    T=\mathrm{d}\eta=\mathrm{d}\cA,\qquad H=h+\widetilde{T}\wedge\eta,\qquad \mathrm{d}T=\mathrm{d}\widetilde{T}=0,\qquad \mathrm{d}h=-\widetilde{T}\wedge T.
\end{equation}
T-duality exchanges $T$ and $\widetilde{T}$, so $T_+$ is even and $T_-$ is odd under the action of T-duality. The torsionful Riemann tensor then reduces as
\begin{align}
    \kern-2mm\mathcal R^{\alpha\beta}=C^{\alpha\beta}-\tfrac12T_-^{\alpha\beta}T,\quad \mathcal R_1^{\alpha\beta}=-\tfrac{1}{2}D_+T_-^{\alpha\beta} ,\quad
    \mathcal R^\alpha=-\tfrac12D_+P^\alpha,\quad\mathcal R_1^\alpha=-\tfrac14T_-^\alpha{}_\beta P^\beta , 
\end{align}
where
\begin{equation}
    C^{\alpha\beta}=R^{\alpha\beta}(\omega_+)-\ft14P^\alpha\wedge P^\beta,\qquad P^\alpha=T_+^\alpha{}_\beta e^\beta,\qquad D_+P^\alpha=dP^\alpha+\omega_+^\alpha{}_\beta\wedge P^\beta.
\end{equation}
Note that $E^{(9)}(\Omega_+)=i_kE^{(10)}(\Omega_+)$ is exact. By transgression, we obtain $E^{(9)}(\Omega_+)=\mathrm{d}Q^{(8)}$, where
\begin{align}
    Q^{(8)}&=-\fft{\epsilon_{\alpha_1\cdots\alpha_9}T_-^{\alpha_1\alpha_2}}{(2\pi)^52^44!}\Bigl(C^{\alpha_3\alpha_4}\wedge C^{\alpha_5\alpha_6}\wedge C^{\alpha_7\alpha_8}-\fft34T_-^{\alpha_3\alpha_4}T\wedge C^{\alpha_5\alpha_6}\wedge C^{\alpha_7\alpha_8}\\
    &\quad+\fft14T_-^{\alpha_3\alpha_4}T_-^{\alpha_5\alpha_6}T\wedge T\wedge C^{\alpha_7\alpha_8}-\fft1{32}T_-^{\alpha_3\alpha_4}T_-^{\alpha_5\alpha_6}T_-^{\alpha_7\alpha_8}T\wedge T\wedge T\Bigr)\wedge D_+P^{\alpha_9}\, .\nn
\end{align}

We are now faced with the issue that $Q^{(8)}$ has indefinite parity under T-duality.  This is not only because $Q^{(8)}$ contains both even and odd powers of $T_-$, but also because $T$ is present without $\widetilde{T}$.  Note, however, that at leading order
\begin{equation}
    Q^{(8)}=-\fft1{(2\pi)^52^44!}\epsilon_{\alpha_1\cdots\alpha_9}T_-^{\alpha_1\alpha_2}C^{\alpha_3\alpha_4}\wedge C^{\alpha_5\alpha_6}\wedge C^{\alpha_7\alpha_8}\wedge D_+P^{\alpha_9}+\cdots,
\end{equation}
is in fact odd under T-duality as expected.  The first T-even contribution to $Q^{(8)}$ arises at quartic order in the field strengths $T_\pm$. Furthermore. its exterior derivative is generically nonzero, so the torsionful Euler density alone does not have definite T-duality parity. The necessity of including additional terms at the nonlinear level beyond the torsionful connection is already well known in the investigation of higher-derivative couplings \cite{Liu:2013dna}.

It remains an open question how to complete this coupling into a supersymmetric invariant in ten dimensions that is compatible with T-duality upon circle reduction.  Since the coupling arises at one loop in string theory, a complete understanding of its T-duality properties may require accounting for string winding modes.  Elucidating the nonlinear completion may also shed light on the IIB origin of this coupling.

\subsection{Open questions}

We believe that by uncovering the spacetime origin of the Type IIA version of Sen's novel dilaton/gravity interaction \eqref{Eq:SenCoupl},  we have just scratched the surface of a much deeper story underlying this coupling, perhaps related to anomalies, which is bound to shed light on its spacetime origin in different corners of string theory. For instance, understanding the Type IIB version of the coupling and its reconciliation with $SL(2, \mathbb{Z})$ symmetry is a clear open challenge that we hope to address soon.

More concretely, an immediate extension of the present note would involve the computation of terms with derivatives of the dilaton and completion of the NSNS sector. Since the only 10d couplings at ten derivatives come from the odd-odd sector, one can imagine that once completed this way the coupling \eqref{Eq:SenCoupl} should give rise to an ${\mathcal N}=1$ superinvariant. Further supersymmetrization to two different ${\mathcal N} = 2$, IIA and IIB respectively, superinvariants would then be the next step. Finally, the implications of these couplings in string compactifications are completely unexplored and definitely require further study.

\subsection*{Acknowledgements}

RM would like to thank the INFN Section of Rome Tor Vergata and the string theory group for truly kind hospitality. 

This work was supported in part by the U.S.\ Department of Energy, Office of Science, Office of High Energy Physics, under Award Number DE-SC0026542 (JL), by Agence Nationale de la Recherche under grant ANR-26-CE27-3203 (RM), and by the INFN ``Iniziativa Specifica'' ST\&FI (RS). The research of AS was supported by NSF grant PHY-2309456.

\subsection*{AI disclosure}

The authors used GPT-6 Astra (OpenAI) and Claude Opus (Anthropic) for editorial assistance, formatting and cross-checks, including assistance with parts of the heat-kernel calculations and the reduction on the circle-fibered background. The authors are fully responsible for the scientific content and final wording of the manuscript.

%
\bibliographystyle{JHEP}
\bibliography{Literatur}
\end{document}